\documentclass[runningheads]{llncs}
\usepackage[T1]{fontenc}
\usepackage[utf8]{inputenc}
\usepackage{graphicx,amsmath,amssymb,booktabs,xcolor,array,upgreek}
\usepackage{url}
\usepackage[hidelinks]{hyperref}
\newcommand{\norm}[1]{\lVert #1 \rVert}
\newcommand{\Rr}{\mathcal{R}}\newcommand{\Cc}{\mathcal{C}}\newcommand{\Mm}{\mathcal{M}}\newcommand{\Ss}{\mathcal{S}}
\newcommand{\ceil}[1]{\overline{\mathrm{PSNR}}_{#1}}
\begin{document}

\title{A Fisher Information Bound for Retrospective Motion Correction and Reconstruction in MRI}
\titlerunning{Fisher Information Bound for Motion Correction}
\author{Alexandra G. Roberts\inst{1} \and Tonmoy Hossain\inst{1} \and Mark Olchanyi\inst{1,2} \and Juan~Eugenio~Iglesias\inst{1,2}}
\authorrunning{A. G. Roberts et al.}
\institute{Harvard Medical School and Massachusetts General Hospital \and Massachusetts Institute of Technology}
\maketitle

\begin{abstract}
The performance of retrospective motion-correction methods is known to be determined by the availability of raw ($k$-space) acquisition data and prior information, yet a formal bound on reconstruction quality remains unexplored. We present a Fisher information bound following the Bayesian Cram\'er--Rao (van Trees) inequality, evaluated with measured or estimated coil sensitivities, noise level, and motion trajectory.
Using Fisher information matrices, we formalize a lower bound on the minimum expected mean-squared error attainable given the signal model, acquisition, and prior distribution. We note this is equivalent to an upper bound on the peak signal-to-noise ratio of any estimator of the underlying image, computed from its expected squared error. We consider a variety of signal models including raw multi-coil $k$-space, the coil-combined complex image, and the magnitude image that is commonly retained in clinical archives, which discard the phase and the individual coils. 
Our bound quantifies the information discarded by coil combination and by the loss of the image phase. We validate the bound on six public datasets and demonstrate implementation over acquisitions with and without the complete signal model. The proposed bound applies to any estimator (biased, learned, or regularized) and is verified within a prespecified Monte Carlo tolerance across 8,946 simulated cases and 189 real-motion reconstructions. We publish our code and simulated data at \url{https://github.com/agr78/Fisher-MoCoBound}.
\end{abstract}

\section{Introduction}
\begin{figure}[!tp]
\centering
\includegraphics[width=\textwidth]{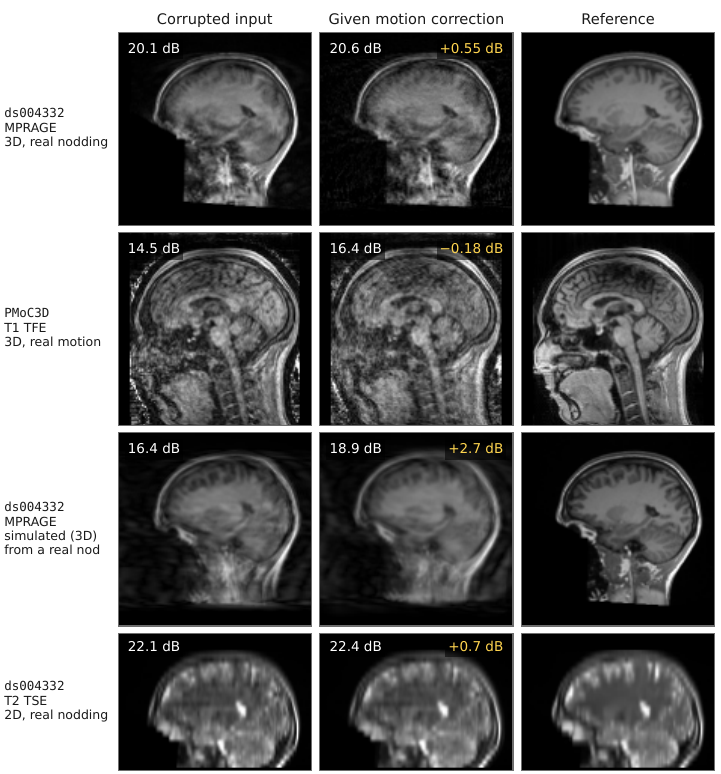}
\caption{Correcting from the magnitude alone, with the motion given: each correction solves for the image whose magnitude, corrupted with that motion, best matches the observed scan (PSNR of the shown slice against the reference, inside the head, with the gain over the corrupted input at upper right). Rows consist of \texttt{ds004332} MPRAGE \cite{ds004332} (3D, real nodding, motion fitted with the reference), \texttt{PMoC3D} T1 TFE \cite{pmoc3d} subject 2 (3D, real motion, per-shot trajectory fitted from the raw data, with the same motion applied in raw $k$-space gaining $+3.78$\,dB as a comparison), simulated corruption of the same reference MPRAGE by its subject's recorded nod (3D, true motion given), and \texttt{ds004332} T2 TSE (2D, real nodding, tracker trajectory). Even with the true motion given, magnitude-only correction leaves the images nearly unchanged and motivates our construction of the bound. Without a motion estimate, the motion must first be inferred from the corrupted image, a further source of error.}
\label{fig:bysignal}
\end{figure}
Rigid head motion and subsequent artifacts are a leading cause of nondiagnostic brain MRI. Ideal corrections exploit the raw multi-coil $k$-space and its phase, but most clinical archives keep only the final magnitude image. Many retrospective correction methods exist, increasingly relying solely on these magnitude images where raw $k$-space and the phase have been discarded \cite{spieker24,loktyushin15} (Fig.~\ref{fig:bysignal}). Reported improvements span fractions of a decibel to double digits. Despite the clinical relevance and interest in retrospective motion correction, estimation of improvement given the retained data for a particular acquisition is unavailable. Instead, motion correction methods are typically compared to one another rather than to the information content retained in their inputs.

We present a bound on the potential improvement of retrospective motion correction methods, based on the Fisher information encoded in a given acquisition. By computing a lower bound on the Bayes mean-squared error of any estimator of the underlying image (including biased, regularized, and learned estimators) 
we provide an upper bound on reconstruction quality in decibels. Three properties make our bound practical: (i) It is computed for a given acquisition, using measured or estimated coil sensitivities, noise level, sampling schedule, motion trajectory, and a voxelwise prior (centered on the observed input in practice, an approximation, Sec.~\ref{sec:bound}). (ii) It generalizes across signal models as the same computation is performed for raw multi-coil data, for the coil-combined complex image, and for the Rician-distributed magnitude. These yield ordered upper bounds in accordance with information loss (Fig.~\ref{fig:ceil}). (iii) It is falsifiable, and a direct solve approaches its upper bound without exceeding it beyond Monte Carlo error in all 8,946 simulated cases, at the fitted motion of 814 magnitude archives and at the real motion of 27 3D scans.

We emphasize that our bounds characterize reconstruction accuracy averaged over a specified image prior and measurement noise. Absolute values therefore depend on the assumed prior and acquisition model, and application to clinical archives is only approximate when these quantities are estimated from the observed data. 
However, the bound holds on real scans and is nearly attained when the acquisition inputs are known (Sec.~\ref{sec:verify}), so it estimates the maximum quality that retrospective correction can reach from the retained data and chosen prior.

\section{Related work}
Cram\'er--Rao analysis is established in MRI for experimental design \cite{bouhrara18} and for noise amplification in parallel imaging, where the geometry factor acts as a voxelwise bound for magnitude and phase reconstruction \cite{pineda06,pruessmann99}. Performance bounds for rigid registration \cite{robinson04,yetik06,aguerrebere16,ketcha17} describe alignment of complete (and generally artifact-free) images. In motion estimation from $k$-space or navigators, Cram\'er--Rao bounds guide trajectory and navigator design \cite{maclaren10}. Voxelwise Fisher analyses of Rician and noncentral-$\chi$ magnitude data compare complex against magnitude estimation but model neither $k$-space encoding nor motion \cite{idier14,bouhrara18}. In PET, Cram\'er--Rao bounds with joint motion estimation \cite{cloquet10} exploit a Poisson system with the classical unbiased bound.
In phase retrieval, the classical bound's failure to constrain regularized estimators has been addressed with a uniform bound \cite{li22}, and Bayesian Cram\'er--Rao bounds have informed imaging-system design in photoacoustics \cite{bcrb_pa24}. 
None of the works above can be naively translated to a practical bound on reconstruction quality for motion-corrupted MRI. Empirical comparisons of signal models and subsequent motion correction include complex versus magnitude training data \cite{shimron22} and multichannel versus coil-combined inputs for learned correction \cite{hewlett24}. Retrospective correction from the magnitude image alone has also been estimated directly \cite{loktyushin15,res_mocodiff}. Our proposed bound covers each of these signal models, supplementing empirical comparison with a verified limit. Recent reviews acknowledge that discarding the raw data limits retrospective correction \cite{spieker24}, but no prior work quantifies that limit independently of the estimator, and none for a specific acquisition under motion. Entrywise bounds on nearly data-consistent solutions \cite{haldar22} characterize the maximum ambiguity of linear inverse problems for any solver. Magnitude data are nonlinear in the image and Rician, and we bound the expected rather than the maximum error. To our knowledge, no existing work describes the quality of motion-corrected MRI reconstruction or compares raw, complex, and magnitude data under such a verified bound.

\section{Methods}
\subsection{Acquisition and signal models}\label{sec:model}
\begin{figure}[t!]
\centering
\includegraphics[width=\textwidth]{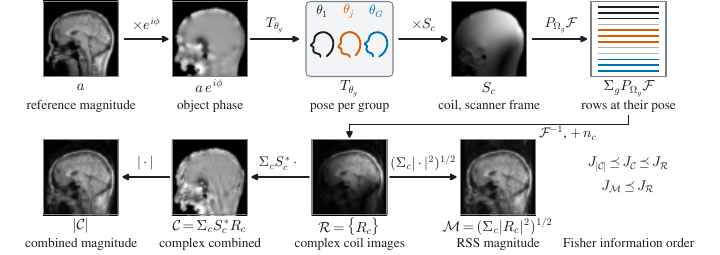}
\caption{The acquisition and signal models, following Eq.~\eqref{eq:coil}. The magnitude image $a$ with object phase $\phi$ is moved to the pose $\theta_g$ of each group of $k$-space rows, weighted by the coil sensitivities $S_c$ fixed in the scanner frame, Fourier encoded, and sampled at the corresponding rows. Then, the (unitary) inverse transform plus noise gives the coil images $\Rr$, from which the complex combination $\Cc$, its modulus $|\Cc|$, and the root-sum-of-squares magnitude $\Mm$ are computed. Fisher matrices obey $J_{|\Cc|}\preceq J_{\Cc}\preceq J_{\Rr}$ and $J_{\Mm}\preceq J_{\Rr}$, and the PSNR upper bounds are ordered accordingly. We illustrate with one \texttt{Calgary-Campinas} volume \cite{souza18}, mid-sagittal plane (2D, measured coils and phase, simulated corruption by a recorded trajectory), phases windowed to $\pm1$\,rad.}
\label{fig:model}
\end{figure}
Let $a\in\mathbb{R}_{\ge0}^{N}$ be the magnitude image supported by $N$ voxels within the subject's head, $\phi\ \in[0,2\uppi)^{N}$ the object phase, and $\theta=(\theta_1,\dots,\theta_G)$ rigid poses at $G$ groups of $k$-space coordinates acquired per repetition, each pose assumed constant while its group is acquired. The motion-corrupted coil image array $R$~\cite{batchelor05} is
\begin{equation}
R \;=\; B\,a + n,\qquad B \;=\; A_{\theta}
\begin{pmatrix} e^{i\phi_1} & \cdots & 0\\ \vdots & \ddots & \vdots\\ 0 & \cdots & e^{i\phi_N} \end{pmatrix},
\label{eq:model}
\end{equation}
where coil channels $c$ index the array as $R_c = B_c a + n_c$, $n$ is a complex Gaussian noise vector of standard deviation $\sigma$ in each real and imaginary part, independent across samples and coils. Operator $A_\theta$ applies each group's pose $\theta_g$ before sampling its $k$-space coordinates under receive-coil sensitivities $S_c$, normalized so that $\sum_c|S_c|^{2}=1$. The groups partition a fully sampled grid, keeping the image domain noise independent across voxels. Conversely, the raw model is evaluated on the acquired $k$-space samples, needs independence only across them, and remains exact under undersampling.
Note that at coil $c$, the coil image is
\begin{equation}
R_c=\mathcal{F}^{-1}\bigg\{\sum_{g=1}^{G}A_{\theta_g,c}(ae^{i \phi})\bigg\}+n_c=\mathcal{F}^{-1}\bigg\{\sum_{g=1}^{G} P_{\Omega_g}\mathcal{F}\,S_c\,T_{\theta_g}\!\big(a\,e^{i\phi}\big)\bigg\}+n_c
\label{eq:coil}
\end{equation}
or the (unitary) inverse Fourier transform of the $k$-space whose group-$g$ coordinates $\Omega_g$ were sampled at rigid pose $T_{\theta_g}$, weighted by $S_c$. The operator $A_\theta$ of Eq.~\eqref{eq:model} contains $\mathcal{F}^{-1}\sum_g A_{\theta_g,c}$ for each coil, with $A_{\theta_g,c}=P_{\Omega_g}\mathcal{F}\,S_c\,T_{\theta_g}$. While the complete signal model in Eq.~\eqref{eq:model} underlies bound assumptions and simulation results, we emphasize that measurements of these inputs are not required for computing the Fisher information bound (Sec.~\ref{sec:sens}).
The bound refers to estimates of the magnitude image $a$ and remaining quantities are (estimated or measured) inputs. The coil sensitivities $S_c$ and noise level $\sigma$ may be measured from a calibration scan or background. The trajectory $\theta$ and phase $\phi$ may be approximated by tracker measurements~\cite{maclaren10}, registration, or a fit to the data~\cite{loktyushin15}. The bound is conditioned on supplied values, so any estimated input results in a computed bound that is also an estimate. We find substituting estimates for exact inputs shifts it by at most 1.45\,dB on real raw-data scans (Sec.~\ref{sec:sens}), and each input except the line order, a protocol property, is estimable from the archived data itself. %
We consider four signal models, with decreasing availability of raw data.%
\begin{equation}
\begin{array}{@{}l@{\quad\ }l@{\;}l@{\;}l@{\quad\ }l@{}}
\Rr = \{R_c\}, & R_c &=& B_c\,a + n_c, & \text{complex coil signal}\\[1pt]
\Cc = \textstyle\sum_c S_c^{*}R_c, & \Cc &=& B_{\Cc}\,a + \textstyle\sum_c S_c^{*}n_c, & \text{combined coil signal}\\[1pt]
|\Cc|, & |\Cc|_j &\sim& \mathrm{Rice} \ \!\big(|(B_{\Cc}a)_j|,\,\sigma\big), & \text{combined magnitude}\\[1pt]
\Mm = \big(\textstyle\sum_c |R_c|^2\big)^{1/2}, & \Mm_j &\sim& \chi_{2L}\!\big((\textstyle\sum_c|(B_c a)_j|^2)^{1/2},\,\sigma\big), & \text{magnitude (RSS)},
\end{array}
\label{eq:types}
\end{equation}
with $B_{\Cc}=\sum_c S_c^{*}B_c$. 
The four models are Gaussian coil noise \cite{henkelman85}, both combinations \cite{roemer90}, and the Rician and noncentral-$\chi$ magnitude statistics \cite{gudbjartsson95,constantinides97}. As noise is independent across voxels $j$, $\chi_{2L}$ denotes the noncentral $\chi$ with $2L$ degrees of freedom for the $L$ coils. In clinical settings the magnitude image is $\Mm$, archived as RSS or comparable vendor combinations and the phase is often discarded. Including the modulus of the ideally combined complex image $|\Cc|$ separates the discarded phase from the coil combination, a small difference in our simulations. 
Figure~\ref{fig:model} depicts the signal models with one pose per group of $k$-space coordinates, object phase and the resulting information retention.

\begin{figure}[t!]
\centering
\includegraphics[width=\textwidth]{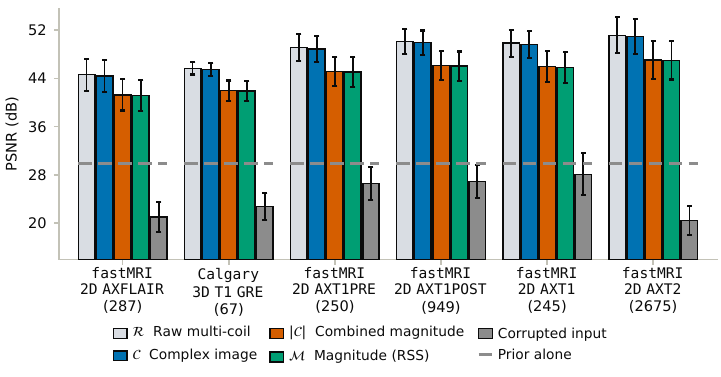}
\caption{Acquisition-specific upper bounds from real multi-coil acquisitions from the 2D axial protocols of \texttt{fastMRI}~\cite{zbontar18} and the 3D T1-weighted gradient-recalled echo of \texttt{Calgary-Campinas}~\cite{souza18}, analyzed for tractability as a single 2D slice each, with its measured coils and phase. Each slice is corrupted with two simulated motion trajectory, a recorded fMRI-realignment~\cite{aomic21,ds000030,ds000228} and an optical-tracker~\cite{ds004332}. Bounds are averaged over the two ($\delta=0.1$). 
Comparing $\Cc$ with $\Mm$ quantifies the information lost with the phase, which nearly vanishes without motion and reaches a median $3.8$\,dB ($0.6$--$8.8$\,dB per scan) under recorded motion. Dataset means differ by up to $6.5$\,dB between datasets.}%
\label{fig:ceil}
\end{figure}

\subsection{The Fisher information bound}\label{sec:bound}
The classical Cram\'er--Rao bound (CRB) is evaluated at the unknown true image and limited to unbiased estimators, excluding regularized and learned reconstructions. Biased extensions require a bias function (intractable for learned mappings) and yield estimator-specific values rather than a single bound.

The van Trees inequality \cite{vantrees68,gill95,schutzenberger57,fsibook} addresses these barriers. The image is a random vector with prior density $\pi$ on its support. The Bayes mean-squared error (MSE, averaged over noise and prior) is bounded for every estimator, biased or not. For any estimator $\hat a(y)$ of $a$ from data $y$ of signal model $\Ss\in\{\Rr,\Cc,|\Cc|,\Mm\}$,
\begin{equation}
\mathbb{E}\,\big[(\hat a-a)(\hat a-a)^{\!\top}\big] \;\succeq\;
\big(\mathbb{E}_{\pi}[J_{\Ss}] + J_{\pi}\big)^{-1},
\label{eq:vantrees}
\end{equation}
the MSE of any estimator is bounded below by the inverse total information, the signal model Fisher information averaged over the prior $\mathbb{E}_{\pi}[J_{\Ss}]$ and prior Fisher information $J_{\pi}$. Quantities such as coil sensitivities, sampling pattern, motion trajectory, noise level, prior center render the bound acquisition-specific.
Averaged over the voxels $W$ of a region of interest (here the brain subset of $N$ support voxels) Eq.~\eqref{eq:vantrees} yields
\begin{equation}
\frac{\mathbb{E}\norm{\hat a-a}_W^2}{|W|}\;\ge\;
\underbrace{\frac{1}{|W|}\,\mathrm{tr}\big[(\mathbb{E}_{\pi}[J_{\Ss}]+J_{\pi})^{-1}\big]_{WW}}_{\beta_{\Ss}}.
\label{eq:bmse}
\end{equation}
We write $\ceil{\Ss} = -10\log_{10} \beta_{\Ss}$, an upper bound on PSNR. The bound holds for the expected squared error, so a single reconstruction can exceed it by chance. Because $-\log$ is convex, the mean of per-case PSNRs is also at least the PSNR of the mean squared error (Jensen's inequality), so our verification averages squared errors before converting to decibels. The bound accepts any density on $a$ with finite Fisher information vanishing at the boundary of its support, encoded through $J_{\pi}$ and easily substituted. For verification we impose a simple intensity bound at each voxel. Independently per voxel, a density is supported on $[\max(0,a^*_j-\delta),\,a^*_j+\delta]$, with midpoint $m_j$ and half-width $h_j$. 
We select the minimizer of Fisher information, the raised-cosine density \cite{huber74,gill95}, with Fisher information exactly $\uppi^2/h_j^2$ for half-width $h_j$. Physically, the prior asserts finite magnitude in a bounded range about a center value $a_j^*$. Though these may be included, we require no assumptions regarding anatomy, spatial structure, correlation across voxels, or normative values. The center is the reference when verifying with exact inputs. In verification the prior is fixed before the data are simulated, so the inequality holds exactly. In practice, centering on the observed input makes the prior data-dependent, an approximation measured in Sec.~\ref{sec:sens}. A method that reconstructs better than the resulting bound therefore draws on knowledge beyond these assumptions. Fisher information matrices in \eqref{eq:vantrees} are defined as the expected outer product of the score,
\begin{equation}
J_{\Ss}(a) \;=\; \mathbb{E}_{y\,|\,a}\big[\nabla_a \log p_{\Ss}(y\,|\,a)\,\nabla_a \log p_{\Ss}(y\,|\,a)^{\!\top}\big].
\label{eq:fisher}
\end{equation}
The expectation is over the data $y$, so the bound is computed from the acquisition model and the prior alone.%

\subsection{Bound derivation}\label{app:scalar}
Beginning from the van Trees inequality \eqref{eq:vantrees}, re-arrange and define $\Delta \;:=\; \mathbb{E}\big[(\hat a-a)(\hat a-a)^{\!\top}\big]\;-\;\big(\mathbb{E}_{\pi}[J_{\Ss}]+J_{\pi}\big)^{-1}$. 
Inequality \eqref{eq:vantrees} states that $\Delta$ is positive semidefinite: $x^{\top}\Delta\,x\ge0$ for every $x$. Choosing $x=e_j$, the indicator of voxel $j$,
\begin{equation}
0\;\le\;e_j^{\top}\Delta\,e_j\;=e_j^{\top}\left(\mathbb{E}\big[(\hat a-a)(\hat a-a)^{\!\top}\big]\;-\;\big(\mathbb{E}_{\pi}[J_{\Ss}]+J_{\pi}\big)^{-1}\right)e_j.
\end{equation}
By the definition of the inner product the first term is $\mathbb{E}\big[(\hat a_j-a_j)^2\big]$, and for any matrix $M$, $e_j^{\top}M e_j$ selects its $(j,j)$ entry, so
\begin{equation}
0\;\le
\mathbb{E}\big[(\hat a_j-a_j)^2\big]\;-\;\Big[\big(\mathbb{E}_{\pi}[J_{\Ss}]+J_{\pi}\big)^{-1}\Big]_{jj}.
\end{equation}
Summing the resulting voxelwise inequalities over $j\in W$,
\begin{equation}
0\;\le
\sum_{j\in W}\mathbb{E}\big[(\hat a_j-a_j)^2\big]\;-\;\sum_{j\in W}\Big[\big(\mathbb{E}_{\pi}[J_{\Ss}]+J_{\pi}\big)^{-1}\Big]_{jj}.
\end{equation}
Using the definition of the $L_2$ norm and trace,
multiply by $1/|W|$ and rearrange to recover Eq.~\eqref{eq:bmse}
\begin{equation}
\frac{\mathbb{E}\norm{\hat a-a}_W^2}{\left|W\right|}\;\ge
\frac{1}{\left|W\right|}\mathrm{tr}\Big[\big(\mathbb{E}_{\pi}[J_{\Ss}]+J_{\pi}\big)^{-1}\Big]_{WW}.
\end{equation}

\subsection{Derivation of the Fisher information matrices}\label{app:fisher}
Throughout, $\theta$, $\phi$, $S_c$, and $\sigma$ are given, whether exact, measured, or estimated. Section~\ref{sec:sens} quantifies how errors in these inputs shift the bound.

\subsubsection{Gaussian signal models ($\Rr$, $\Cc$).}\label{app:gauss}
We derive the two Gaussian Fisher matrices of \eqref{eq:rician}, $J_{\Rr}$ %
and $J_{\Cc}$, %
using the data $y=\Pi a+n$ with $\Pi\in\{B,\,B_{\Cc}\}$ and $n$ circularly symmetric complex Gaussian thermal coil noise. %
Conditioned on the image, the data are complex Gaussians, $y\,|\,a\sim\mathcal{N}_{\mathbb{C}}\big(\Pi a,\,2\sigma^{2}I\big)$, with density $p(y\,|\,a)=\big(2\uppi\sigma^{2}\big)^{-m}\exp\!\big(-(y-\Pi a)^{H}(y-\Pi a)/2\sigma^{2}\big)$ over $m$ complex samples. Taking the logarithm, with $\mathrm{c}=-m\log(2\uppi\sigma^{2})$ gives $\log p(y|a)=-(y-\Pi a)^{H}(y-\Pi a)/2\sigma^{2}+\mathrm{c}$. Differentiating with respect to coordinate $a_k$,
let $r=y-\Pi a$, so $\partial r/\partial a_k=-\pi_k$, the $k$-th column of $\Pi$. By the product rule, and scalar conjugate $r^{H}\pi_k$,
\begin{equation}
\begin{aligned}
\frac{\partial}{\partial a_k}\log p(y|a)
&=-\frac{1}{2\sigma^{2}}\Big[\Big(\frac{\partial r}{\partial a_k}\Big)^{\!H}r+r^{H}\,\frac{\partial r}{\partial a_k}\Big]
=\frac{\pi_k^{H}r+r^{H}\pi_k}{2\sigma^{2}}\\
&=\frac{\pi_k^{H}r+\overline{\pi_k^{H}r}}{2\sigma^{2}}
=\frac{\mathrm{Re}\big(\pi_k^{H}r\big)}{\sigma^{2}}.
\end{aligned}
\end{equation}
Evaluating at
the true image $a$ gives $r=y-\Pi a=(\Pi a+n)-\Pi a=n$ with score $s = \nabla_a\log p=\mathrm{Re}\big(\Pi^{H}(y-\Pi a)\big)/\sigma^{2}=\mathrm{Re}(\Pi^{H}n)/\sigma^{2}$. The Fisher matrix $J$ is the second moment of this score $s$.
\begin{equation}
    J = \mathbb{E}\left[ss^{\top}\right]=\mathbb{E}\left[\frac{\mathrm{Re}(\Pi^{H}n)}{\sigma^{2}}\left(\frac{\mathrm{Re}(\Pi^{H}n)}{\sigma^{2}}\right)^{\top}\right].
\end{equation}
By $\mathrm{Re}(\Pi^{H}n) = \big(\Pi^{H}n + \overline{\Pi^{H}n}\big)/2$,
$J %
=\mathbb{E}\big[(\Pi^{H}n+\overline{\Pi^{H}n})(\Pi^{H}n+\overline{\Pi^{H}n})^{\top}\big]/4\sigma^{4}$.
Using $(\Pi^{H}n)^{\top}=n^{\top}(\Pi^{H})^{\top}=n^{\top}\bar\Pi$ and $(\overline{\Pi^{H}n})^{\top}=(\Pi^{H}n)^{H}%
=n^{H}\Pi$,
$J = \mathbb{E}\big[\big(\Pi^{H}n + \overline{\Pi^{H}n}\big)\big(n^{\top}\bar\Pi + n^{H}\Pi\big)\big]/4\sigma^{4}$.
Distributing with $\overline{\Pi^{H}n}\,n^{\top}\bar\Pi=\overline{\Pi^{H}n\,n^{H}\Pi}$ and $\overline{\Pi^{H}n}\,n^{H}\Pi=\overline{\Pi^{H}n\,n^{\top}\bar\Pi}$, $J = \mathbb{E}\big[\Pi^{H}n\,n^{\top}\bar\Pi + \Pi^{H}n\,n^{H}\Pi
   + \overline{\Pi^{H}n\,n^{H}\Pi} + \overline{\Pi^{H}n\,n^{\top}\bar\Pi}\big]/4\sigma^{4}$.
By linearity of expectation
and circularly symmetric noise model, $\mathbb{E}[nn^{H}]=2\sigma^{2}I$ and $\mathbb{E}[nn^{\top}]=0$,
\begin{equation}
J = \frac{2\sigma^{2}\,\Pi^{H}\Pi + 2\sigma^{2}\,\overline{\Pi^{H}\Pi}}{4\sigma^{4}}
 = \frac{\mathrm{Re}(\Pi^{H}\Pi)}{\sigma^{2}}.
\end{equation}
So $J_{\Rr}=\mathrm{Re}(B^{H}B)/\sigma^{2}$ and $J_{\Cc}=\mathrm{Re}(B_{\Cc}^{H}B_{\Cc})/\sigma^{2}$.

\subsubsection{Magnitude signal models ($|\Cc|$, $\Mm$).}\label{app:mag}
Noise independence across voxels (a fully sampled grid, Sec.~\ref{sec:model}) factorizes the likelihood as $p(y|a)=\prod_j p_L\big(y_j;\lambda_j(a),\sigma\big)$. Taking the logarithm $\log p(y|a)=\sum_j \log p_L\big(y_j;\lambda_j(a),\sigma\big)$ and differentiating with respect to $a_k$ by the chain rule $\partial_{a_k}=\sum_i(\partial\lambda_i/\partial a_k)\,\partial_{\lambda_i}$ and defining $q_j=\partial_{\lambda_j}\log p_L(y_j;\lambda_j,\sigma)$ gives a voxelwise score,
\begin{equation}
\frac{\partial}{\partial a_k}\log p=\sum_j q_j\,\frac{\partial\lambda_j}{\partial a_k}.
\end{equation}
In matrix form, with $G_{jk} =\partial\lambda_j/\partial a_k$, $\nabla_a\log p=G^{\top}q$. Applying definition \eqref{eq:fisher}, with $G$ fixed for given $a$, $J=\mathbb{E}\big[G^{\top}q\,q^{\top}G\big]=G^{\top}\,\mathbb{E}[qq^{\top}]\,G$. Each $q_j$ is a score with zero mean. By independence across voxels, $J_\lambda=\mathbb{E}[qq^{\top}]$ is diagonal, and its $(j,j)$ entry is $\kappa_L(\lambda_j/\sigma)/\sigma^{2}$. This is the Fisher information of a noncentral-$\chi$ variate with $2L$ degrees of freedom about its $\lambda_j$~\cite{idier14,bouhrara18}, evaluated numerically, so the Fisher information about $a$ is
\begin{equation}
J=G^{\top}\mathrm{diag}\!\Big(\frac{\kappa_L(\lambda_j/\sigma)}{\sigma^{2}}\Big)G.
\end{equation}
We now compute $G$ for each magnitude model. For $|\Cc|$, $\lambda_j=|c_j|$ with $c=B_{\Cc}a$. Differentiating $\lambda_j^{2}=\bar c_j c_j$ with respect to $a_k$ gives
$2\lambda_j\,\partial\lambda_j/\partial a_k=2\,\mathrm{Re}\big(\bar c_j\,(B_{\Cc})_{jk}\big)$ and dividing by $2\lambda_j$, with $u=c/|c|$ the unit phasor of $c$ (elementwise, for $\lambda_j>0$) provides $\partial\lambda_j/\partial a_k=\mathrm{Re}\big(\bar u_j\,(B_{\Cc})_{jk}\big)$, so $G_{|\Cc|}=\mathrm{Re}\big(\mathrm{diag}(\bar u)B_{\Cc}\big)$, used with $L=1$. For $\Mm$, $\lambda_j=(\sum_c|\mu_{c,j}|^{2})^{1/2}$ with $\mu_c=B_c a$. The same differentiation applied per coil and summed gives
\begin{equation}
\frac{\partial\lambda_j}{\partial a_k}=\sum_c\mathrm{Re}\big(\bar v_{c,j}\,(B_c)_{jk}\big),
\qquad v_{c,j}=\frac{\mu_{c,j}}{\lambda_j},
\end{equation}
so $G_{\Mm}=\sum_c\mathrm{Re}\big(\mathrm{diag}(\bar v_c)B_c\big)$, used with $\kappa_L$ at the coil count $L$. Collecting the four matrices,
\begin{equation}
\begin{aligned}
J_{\Rr}&=\frac{\mathrm{Re}(B^{H}B)}{\sigma^{2}}, &
J_{|\Cc|}&=G_{|\Cc|}^{\top}\,\mathrm{diag}\!\Big(\frac{\kappa_{1}(\lambda_j/\sigma)}{\sigma^{2}}\Big)\,G_{|\Cc|},\\
J_{\Cc}&=\frac{\mathrm{Re}(B_{\Cc}^{H}B_{\Cc})}{\sigma^{2}}, &
J_{\Mm}&=G_{\Mm}^{\top}\,\mathrm{diag}\!\Big(\frac{\kappa_{L}(\lambda_j/\sigma)}{\sigma^{2}}\Big)\,G_{\Mm}.
\end{aligned}
\label{eq:rician}
\end{equation}
$J_{\Rr}$ and $J_{\Cc}$ are independent of $a$, so $\mathbb{E}_\pi[J]=J$. The Fisher matrices of models $|\Cc|$ and $\Mm$ depend on $a$ through the noncentralities $\lambda$ and $G$, so their $\mathbb{E}_\pi[J]$ is averaged over prior draws (Sec.~\ref{app:checks}). Since $\Cc$ and $\Mm$ are functions of $\Rr$, and $|\Cc|$ of $\Cc$, data processing gives $J_{|\Cc|}\preceq J_{\Cc}\preceq J_{\Rr}$ and $J_{\Mm}\preceq J_{\Rr}$, an order the prior average preserves.

\subsubsection{The prior term.}\label{app:prior}
Each voxel's prior is the raised-cosine density centered at $m_j$ with half-width $h_j$, on $[m_j-h_j,\,m_j+h_j]$,
\begin{equation}
\pi_j(x)=\frac{\cos^{2}\!\big(\omega_j(x)\big)}{h_j},
\qquad \omega_j(x)=\frac{\uppi(x-m_j)}{2h_j}.
\end{equation}
Taking the logarithm, $\log\pi_j=2\log\cos \omega_j-\log h_j$. Differentiating, with $\omega_j'(x)=\uppi/(2h_j)$ gives $(d/dx)\log\pi_j(x)=-2\tan\!\big(\omega_j(x)\big)\,\omega_j'(x)=-(\uppi/h_j)\tan\omega_j(x)$. The prior's Fisher information is the second moment of this score under $\pi_j$,
\begin{equation}
J_{\pi,jj}=\Big(\frac{\uppi}{h_j}\Big)^{2}\int_{m_j-h_j}^{m_j+h_j}\tan^{2}\!\big(\omega_j(x)\big)\,\frac{\cos^{2}\!\big(\omega_j(x)\big)}{h_j}\,dx.
\end{equation}
Since $\tan^{2}\omega\,\cos^{2}\omega=\sin^{2}\omega$, $J_{\pi,jj}=(\uppi/h_j)^{2}\,h_j^{-1}\int_{m_j-h_j}^{m_j+h_j}\sin^{2}\!\big(\omega_j(x)\big)\,dx$. Substituting $t=x-m_j$ and using $\sin^{2}\omega=(1-\cos 2\omega)/2$ yields $\int_{m_j-h_j}^{m_j+h_j}\sin^{2}\!\big(\omega_j(x)\big)\,dx
=\int_{-h_j}^{h_j}\big(1-\cos(\uppi t/h_j)\big)/2\,dt$. The cosine completes one full period over the interval and integrates to zero, leaving $\int_{-h_j}^{h_j}\big(1-\cos(\uppi t/h_j)\big)/2\,dt=h_j$, so $J_{\pi,jj}=\uppi^{2}/h_j^{2}$. Independence across voxels makes $J_{\pi}$ diagonal. 

\subsubsection{Implementation and numerical precision.}\label{app:checks}
Fast rotations use three Fourier shears per rotation axis~\cite{paeth86}, which keep each pose exactly unitary. In 2D, $\mathbb{E}_\pi[J]+J_\pi$ is formed on the support and inverted densely ($85$\,s per $128^{2}$ scan). In 3D the trace is estimated with Hutchinson's estimator~\cite{hutchinson90} on $W$ with preconditioned conjugate-gradient solves. For the magnitude models, $\mathbb{E}_\pi[J]$ is averaged over eight prior draws, and Richardson extrapolation~\cite{richardson11} corrects the bias of inverting a sample mean (median $0.03$\,dB, at most $1.06$\,dB, with eight and $32$ draws agreeing within $0.01$\,dB). Numerical checks reproduce a closed-form single-coil bound to $10^{-4}$\,dB, operator adjointness to $10^{-6}$, the model ordering and its limiting cases, and the tabulated $\kappa_L$ against adaptive quadrature within $0.002\%$. The accuracy of a computed bound is limited by its inputs rather than its implementation (Sec.~\ref{sec:sens}).

\section{Results}\label{sec:results}

\begin{figure}[!t]
\centering
\includegraphics[width=\textwidth]{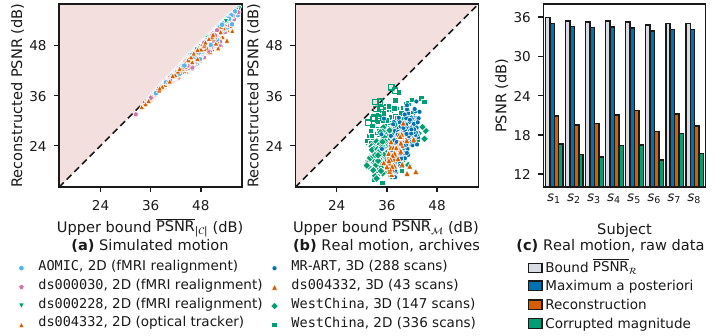}
\caption{Reconstructed PSNR versus the computed upper bound. %
(a) Simulated motion, 8,946 2D cases (Sec.~\ref{sec:data}), all inputs given, MAP solver. (b) Real motion in magnitude archives corrected by the same solver at the fitted motion and noise level with one nominal coil ($\Mm=|\Cc|$). All stay below the bound except two hollow points; hollow marks a scan closer to its motionless reference than the $2\sigma^2$ noise floor of two independent scans. (c) Real motion with raw data (\texttt{PMoC3D}~\cite{pmoc3d}, undersampled, bound $\Rr$), means per subject over 27 acquisitions.}
\label{fig:verify}
\end{figure}

\subsection{Data and verification protocol}\label{sec:data}
Simulations (Figs.~\ref{fig:ceil} and \ref{fig:verify}a) use one slice near the center of each of 4,473 real multi-coil acquisitions (an approximation verified on 100 whole acquisitions), 4,406 from the 2D axial protocols of \texttt{fastMRI}~\cite{zbontar18} and 67 3D T1-weighted volumes from \texttt{Calgary-Campinas}~\cite{souza18}, with their measured coils and phase. Each slice is corrupted in two separate simulations by recorded head trajectories, one from fMRI realignment (\texttt{AOMIC}~\cite{aomic21}, \texttt{ds000030}~\cite{ds000030}, \texttt{ds000228}~\cite{ds000228}; 67 runs) and one from an optical tracker (\texttt{ds004332}~\cite{ds004332}; 44 traces). Real motion is estimated from magnitude archives that pair a corrupted scan with a motionless reference (\texttt{WestChina}~\cite{westchina26}, 336 2D and 147 3D; \texttt{MR-ART}~\cite{mrart22}, 288 3D; \texttt{ds004332}, 43 3D) and from raw $k$-space with per-shot motion (\texttt{PMoC3D}~\cite{pmoc3d}, 27 3D acquisitions of 8 subjects). Intensities are normalized so that the peak of the PSNR is 1, using the 99th (simulations) or 99.9th (archives, \texttt{PMoC3D}) intensity percentile. An independent MAP solver (Rician likelihood and the bound's prior for magnitude data, a quadratic surrogate for raw data, with motion and other inputs given) reconstructs two truths drawn from the prior per case. A case exceeds its bound if the PSNR of the pooled squared error is more than $0.3$\,dB above it, about three standard errors of a paired truth estimate.

\subsection{Bound verification against estimators}\label{sec:verify}
For all 8,946 simulated 2D cases (Fig.~\ref{fig:verify}a) the reconstructed PSNR does not exceed its upper bound by more than the prespecified $0.3$\,dB tolerance. We observe a median gap of $0.55$\,dB and minimum gap of $-0.21$\,dB, and the bound predicts the achieved PSNR ($r=0.99$, slope of $1.00$ over $32$--$57$\,dB). Resolving the 195 cases above the identity line with 16 truths against a 32-draw bound leaves three above it, by at most $0.01$\,dB. On 27 real 3D scans (raw $k$-space signal model, Fig.~\ref{fig:verify}c), the MAP solver with given inputs and simulated truths drawn from the prior stays $0.84$--$0.96$\,dB below each acquisition's bound.
Neither the six candidate reconstructions nor the corrupted magnitude archive of each acquisition ($189$ values in all) exceeds the bound.
On 814 magnitude archives with real motion, 336 2D and 147 3D scans from \texttt{WestChina}~\cite{westchina26}, 288 3D scans from \texttt{MR-ART}~\cite{mrart22} and 43 from \texttt{ds004332}~\cite{ds004332}, each with one trajectory fit to all of its slices (three per 3D scan), the same MAP solver corrects the archived magnitude images at the fitted motion and noise level, scored against their motionless references (Fig.~\ref{fig:verify}b). It exceeds the bound only on two 2D scans with almost no motion that differ from their references by less than the $2\sigma^2$ floor of two independent noisy scans. This suggests the noise level estimated from the background is overstated, resulting in an artificially low bound. On scans simulated at the same motion and noise level, the MAP solution observes the bound in every case (median gap $0.42$\,dB, minimum $0.02$\,dB). For the same reason, we exclude archives reconstructed or post-processed with proprietary denoising (identified from series descriptions) or whose background allows no noise estimate, since their acquisition noise level cannot be measured from the image.

\subsection{Sensitivity to estimated inputs}\label{sec:sens}
Replacing simulated inputs by estimates of the prior center, object phase and noise level shifts the 27 real-scan upper bounds by at most $1.45$\,dB (median $0.54$). In 2D simulation, nominal coils shift the bounds by at most $0.3$\,dB ($95$th percentile) and zero object phase by at most $0.19$\,dB. An interleaved instead of sequential line order shifts the magnitude bounds by a median $0.3$\,dB ($95$th percentile $0.9$\,dB, at most $2.6$\,dB). If the line order is unknown, fitting the motion under an assumed order can lower the bound by up to $3.6$\,dB, so the motionless bound, which motion lowered in every archive, may then serve as the limit. Finally, a widened prior ($\delta=0.3$) retains the ordering in all $200$ cases tested and reduces the median phase loss from $3.8$ to $3.3$\,dB.

\section{Discussion}
We formalize the reconstruction quality supported by retrospective motion correction in MRI. This Fisher information bound reflects the signal model and prior knowledge, quantifying the loss in discarded phase under deliberately minimal assumptions. Reconstructions realize far larger gaps in practice (Fig.~\ref{fig:verify}c) and magnitude correction methods operate against an information limit requiring prior knowledge beyond the data. Our proposed bound decomposes improvements into information from assumed priors and measured data. Other priors (anatomy, spatial structure, learned regularities) raise the upper bound through $J_{\pi}$. We avoid these so the bounds remain assumption-minimal and show in Fig.~\ref{fig:verify}b that an observed bound can be constructed from supervised pairs alone, applicable to the learned estimator setting (which rarely includes noise level and trajectory data). Matching a learned estimator requires changing only the prior, as a score-based model supplies $\nabla_a\log\pi$ for $J_{\pi}$ and samples for $\mathbb{E}_{\pi}[J]$ to give the bound under that prior.

We constrain our analysis to rigid motion, in plane for the 2D models, and on real archives the nominal model (one coil, zero phase, in-plane rigid motion, nominal line order) partly explains corruption, so correcting archived scans results in marginal gains even with motion fitted against the paired motionless scan. On archives two losses compound: discarding the phase lowers the bound itself (a median $3.8$\,dB under motion), and approaching even that lower bound requires the phase, coils and line order the archive no longer records. Image domain bounds assume fully sampled acquisitions, as undersampling correlates voxel noise, while the raw bound remains exact. On archived scans, the bound carries an input uncertainty of up to about $1.5$\,dB from estimation error and about $1$\,dB more without the line order (Sec.~\ref{sec:sens}), and real archives corroborate it unless the background overstates their noise, e.g., after denoising (Sec.~\ref{sec:verify}). Future work will investigate independently learned anatomical priors, uncertainty in acquisition parameters, and more realistic models of clinical image reconstruction. We hope formalizing this bound will improve interpretation and construction of retrospective motion correction methods in MRI.

\clearpage
\subsubsection*{LLM disclosure.}
Claude (Anthropic) assisted with code for the experiments and literature search. Claude was also used to verify and restructure derivations and for sentence-level revisions. Ideas, claims, and responsibility for this work belong to the authors.


\begin{thebibliography}{32}
\bibitem{spieker24} Spieker, V., et al.: Deep learning for retrospective motion correction in MRI: a comprehensive review. IEEE TMI 43(2), 846--859 (2024)
\bibitem{loktyushin15} Loktyushin, A., et al.: Retrospective motion correction of magnitude-input MR images. In: MLMMI (ICML workshop), LNCS 9487, 3--12 (2015)
\bibitem{bouhrara18} Bouhrara, M., Spencer, R.G.: Fisher information and Cram\'er--Rao lower bound for experimental design in parallel imaging. MRM 79(6), 3249--3255 (2018)
\bibitem{pineda06} Pineda, A.R., Lew, C., Bammer, R.: The geometry factor as a Cram\'er--Rao bound for magnitude and phase. In: Proc. ISMRM 14, abstract 2469 (2006)
\bibitem{pruessmann99} Pruessmann, K.P., et al.: SENSE: sensitivity encoding for fast MRI. MRM 42(5), 952--962 (1999)
\bibitem{robinson04} Robinson, D., Milanfar, P.: Fundamental performance limits in image registration. IEEE TIP 13(9), 1185--1199 (2004)
\bibitem{yetik06} Yetik, I.S., Nehorai, A.: Performance bounds on image registration. IEEE TSP 54(5), 1737--1749 (2006)
\bibitem{aguerrebere16} Aguerrebere, C., Delbracio, M., Bartesaghi, A., Sapiro, G.: Fundamental limits in multi-image alignment. IEEE TSP 64(21), 5707--5722 (2016)
\bibitem{ketcha17} Ketcha, M.D., et al.: Effects of image quality on the fundamental limits of image registration accuracy. IEEE TMI 36(10), 1997--2009 (2017)
\bibitem{maclaren10} Maclaren, J., et al.: Navigator accuracy requirements for prospective motion correction. MRM 63(1), 162--170 (2010)
\bibitem{idier14} Idier, J., Collewet, G.: Properties of Fisher information for Rician distributions and consequences in MRI. Research report, HAL hal-01072813 (2014)
\bibitem{cloquet10} Cloquet, C., Goldman, S., Defrise, M.: Cram\'er--Rao bound for gated PET. In: IEEE Nuclear Science Symp. and Medical Imaging Conf. Record, pp. 2267--2272 (2010)
\bibitem{li22} Li, Z., Fessler, J.A.: Uniform Cram\'er--Rao lower bound analysis for phase retrieval algorithms: an empirical study. In: Proc. Asilomar Conf. Signals, Systems, and Computers, pp. 111--115 (2022)
\bibitem{bcrb_pa24} Scope Crafts, E., Anastasio, M.A., Villa, U.: Optimizing quantitative photoacoustic imaging systems: the Bayesian Cram\'er--Rao bound approach. arXiv:2410.09557 (2024)
\bibitem{shimron22} Shimron, E., et al.: Implicit data crimes: machine learning bias arising from misuse of public data. PNAS 119(13) (2022)
\bibitem{hewlett24} Hewlett, M., Petrov, I., Johnson, P.M., Drangova, M.: Deep-learning-based motion correction using multichannel MRI data: a study using simulated artifacts in the fastMRI dataset. NMR Biomed. 37(10), e5179 (2024)
\bibitem{res_mocodiff} Safari, M., et al.: Res-MoCoDiff: residual-guided diffusion models for motion artifact correction in brain MRI. Phys. Med. Biol. 70(20), 205022 (2025)
\bibitem{haldar22} Haldar, J.P.: On ambiguity in linear inverse problems: entrywise bounds on nearly data-consistent solutions and entrywise condition numbers. IEEE TSP 71, 1083--1092 (2023)
\bibitem{batchelor05} Batchelor, P.G., Atkinson, D., Irarr\'azaval, P., Hill, D.L.G., Hajnal, J., Larkman, D.: Matrix description of general motion correction applied to multishot images. MRM 54(5), 1273--1280 (2005)
\bibitem{henkelman85} Henkelman, R.M.: Measurement of signal intensities in the presence of noise in MR images. Med. Phys. 12(2), 232--233 (1985)
\bibitem{roemer90} Roemer, P.B., Edelstein, W.A., Hayes, C.E., Souza, S.P., Mueller, O.M.: The NMR phased array. MRM 16(2), 192--225 (1990)
\bibitem{gudbjartsson95} Gudbjartsson, H., Patz, S.: The Rician distribution of noisy MRI data. MRM 34(6), 910--914 (1995)
\bibitem{constantinides97} Constantinides, C.D., Atalar, E., McVeigh, E.R.: Signal-to-noise measurements in magnitude images from NMR phased arrays. MRM 38(5), 852--857 (1997)
\bibitem{vantrees68} Van Trees, H.L.: Detection, Estimation, and Modulation Theory, Part I. Wiley, New York (1968)
\bibitem{gill95} Gill, R.D., Levit, B.Y.: Applications of the van Trees inequality: a Bayesian Cram\'er--Rao bound. Bernoulli 1(1--2), 59--79 (1995)
\bibitem{schutzenberger57} Sch\"utzenberger, M.P.: A generalization of the Fr\'echet--Cram\'er inequality to the case of Bayes estimation. Bull. Amer. Math. Soc. 63, 142 (1957)
\bibitem{fsibook} Rezaei, A., Caire, G.: Statistical Inference, Detection and Estimation. Online textbook, ch.~24. \url{https://telecommbook.com/book/fsi/ch24/s01}
\bibitem{huber74} Huber, P.J.: Fisher information and spline interpolation. Ann. Statist. 2(5), 1029--1033 (1974)
\bibitem{zbontar18} Zbontar, J., et al.: fastMRI: an open dataset and benchmarks for accelerated MRI. arXiv:1811.08839 (2018)
\bibitem{souza18} Souza, R., et al.: An open, multi-vendor, multi-field-strength brain MR dataset and analysis of publicly available skull stripping methods agreement. NeuroImage 170, 482--494 (2018)
\bibitem{pmoc3d} Wang, K., Klug, T., Ruschke, S., Kirschke, J.S., Heckel, R.: Reliable evaluation of MRI motion correction: dataset and insights. In: ICLR (2026). arXiv:2506.05975
\bibitem{aomic21} Snoek, L., et al.: The Amsterdam Open MRI Collection, a set of multimodal MRI datasets for individual difference analyses. Sci. Data 8, 85 (2021)
\bibitem{ds000030} Poldrack, R.A., et al.: A phenome-wide examination of neural and cognitive function. Sci. Data 3, 160110 (2016)
\bibitem{ds000228} Richardson, H., Lisandrelli, G., Riobueno-Naylor, A., Saxe, R.: Development of the social brain from age three to twelve years. Nat. Commun. 9, 1027 (2018)
\bibitem{ds004332} Ganz, M., Eichhorn, H.: Datasets with and without deliberate head movements for evaluating markerless prospective motion correction and selective reacquisition in a general clinical protocol for brain MRI. OpenNeuro ds004332 (2024). \url{https://doi.org/10.18112/openneuro.ds004332.v1.3.0}
\bibitem{mrart22} N\'arai, \'A., et al.: Movement-related artefacts (MR-ART) dataset of matched motion-corrupted and clean structural MRI brain scans. Sci. Data 9, 630 (2022)
\bibitem{westchina26} Ma, K., Gao, R., Xia, C., Gong, Q., Sun, H.: A clinical brain MRI dataset of naturally occurring motion artifacts with paired artifact-free images. Sci. Data (2026). \url{https://doi.org/10.1038/s41597-026-08395-6}
\bibitem{richardson11} Richardson, L.F.: The approximate arithmetical solution by finite differences of physical problems involving differential equations, with an application to the stresses in a masonry dam. Philos. Trans. R. Soc. Lond. A 210, 307--357 (1911)
\bibitem{hutchinson90} Hutchinson, M.F.: A stochastic estimator of the trace of the influence matrix for Laplacian smoothing splines. Commun. Stat. Simul. Comput. 19(2), 433--450 (1990)
\bibitem{paeth86} Paeth, A.W.: A fast algorithm for general raster rotation. In: Proc. Graphics Interface '86, pp. 77--81 (1986)

\end{thebibliography}
\end{document}